# Realization and Investigation of Kagome spin ice state in the frustrated intermetallic compound HoAgGe

Xueling Cui[1], Noah Oefele[2], Jiesen Guo[1], Zhenyu Wang[1], Yoshi Tokiwa[3], Nvsen Ma[1], Hao Deng[4,5], Philipp Gegenwart[2*] and Kan Zhao[1*]

[1]*School of Physics, Beihang University, Beijing 100191, China*

[2]*Experimentalphysik VI, Center for Electronic Correlations and Magnetism, University of Augsburg, 86159 Augsburg, Germany*

[3]*Advanced Science Research Center, Japan Atomic Energy Agency, Tokai, Japan*

[4]*State Key Laboratory of Quantum Functional Materials, School of Physical Science and Technology, ShanghaiTech University, Shanghai 201210, China*

[5]*ShanghaiTech Laboratory for Topological Physics, ShanghaiTech University, Shanghai 201210, China*

*Contact author: philipp.gegenwart@physik.uni-augsburg.de; kan_zhao@buaa.edu.cn

# Abstract

Neutron scattering is a core characterization technique for probing the magnetic structures, spin dynamics, and microscopic interactions of magnetic materials, and plays an irreplaceable role in the investigation of exotic states in geometrically frustrated magnets. Based on the precise determination of magnetic structures and spin correlations via single-crystal neutron scattering, the intermetallic compound HoAgGe has been demonstrated as a faithful solid-state realization of kagome spin ice, serving as a new material platform for studying magnetic transitions and excitations. We review recent progress in magnetism, thermodynamics, and electronic transport, discussing the zero-field multistage ordering, phase transition, the distinguishing of time-reversal symmetry (TRS) breaking and hidden symmetries, and the comparison of HoAgGe with related spin-ice and kagome systems. HoAgGe exhibits a distinctive multistage ordering sequence as temperature varies. Upon cooling from the high-temperature paramagnetic state, short-range ice correlations first develop. The system then undergoes a three-dimensional XY transition with spontaneous TRS breaking, forming a partially ordered phase with fluctuating magnetic charges, before ultimately arriving at the fully ordered ground state. Although the time-reversal partners in HoAgGe exhibit zero net magnetization and are indistinguishable via conventional magnetic measurements, they can be resolved and selected by a nonlinear magnetic susceptibility tied to the kagome ice rule. The system features an anomalous Hall effect (AHE) with large anomalous Hall conductivity and a topological Hall contribution under magnetic fields parallel to the kagome plane, alongside a second-order nonlinear transverse conductivity under zero field. Interestingly, the AHE and magnetoresistance responses exhibit hysteresis, whereas the magnetization does not. This demonstrates that transport measurements serve as a powerful probe of hidden symmetries in metallic frustrated spin systems. These observations further broaden the physical landscape of the kagome spin ice system, offering new insights into its magnetic ordering and topological excitation mechanisms.

# 1. Introduction

Neutron scattering is a pivotal technique for microscopic materials characterization, leveraging the electrical neutrality, angstrom wavelengths, intrinsic magnetic moment, and meV energies of neutrons [1-5]. It can not only accurately resolve long-range ordered magnetic structures and short-range magnetic correlations via elastic scattering, enabling direct localization of light atoms, isotopes, and magnetic moments, but also quantitatively characterize microscopic dynamic processes such as lattice vibrations and spin excitations through inelastic scattering [3-5]. Compatible with extreme environments like ultralow temperatures, high pressures and high magnetic fields, neutron scattering occupies an irreplaceable position in condensed matter physics and advanced materials development.

In the field of condensed matter physics, geometrically frustrated magnets serve as important platforms for exploring exotic magnetic phases [6-16], such as spin ice, and are among the prime targets for neutron scattering studies. Typical realizations of spin ice are found in pyrochlore-structured $Dy_2Ti_2O_7$ and $Ho_2Ti_2O_7$, in which four nearest-neighbor Ising-like spins sitting at the vertices of a tetrahedron are forced by the exchange and dipolar interactions to obey the “ice rule”: two spins pointing into and the other two pointing out of the tetrahedron. Such a local constraint can lead to a macroscopic number of degenerate ground states or an extensive ground state entropy [8-14]. The pyrochlore spin ice features alternating triangular and kagome lattice layers along [111] direction [Fig. 1(a)]. For a field parallel to a [111] direction, the Ising spins on the triangular lattice first flip, while spins on kagome lattice retain their degrees of freedom, leaving a reduced but non-zero residual entropy [17-19]. This state is termed kagome ice, which remains stable over a certain range of magnetic field [Fig. 1(b)]. Further field flips the kagome spins, yielding full order and zero residual entropy.

Over the past two decades, Kagome spin ice has emerged as a unifying conceptual framework, bridging spin-ice physics in pyrochlore compounds, artificial spin-ice systems, and quantum magnetism in frustrated kagome-lattice materials. In two dimensions (2D), ice rules are defined for in-plane Ising-like classical spins residing on the kagome lattice, which require two-in-one-out or one-in-two-out local arrangements of the spins on its triangles [20-22]. In contrast to three-dimensional (3D) spin ice, where magnetic charges are exclusively excited defects, there is one magnetic charge per triangular plaquette on kagome lattice, which is the kagome counterpart of a magnetic monopole. Interactions between magnetic charges give rise to a series of unique magnetic orders and excitations in kagome spin ice upon cooling. For a kagome spin ice with only nearest-neighbor ferromagnetic coupling $J_1$, the ground-state entropy of the model reaches 0.501 $k_B$ per spin.

This degeneracy can be removed with the help of either a second-neighbor interaction $J_2$ or a long-range dipolar interaction $J_{DD}$, and the dipolar interaction acts as an effective

Coulomb interaction between the monopoles on neighboring triangular plaquettes [20-23]. Once the ice rule is established (the Ice I regime in Fig. 2(a)), the $J_1$-$J_2$ and $J_1$-$J_{DD}$ (kagome dipolar spin-ice) models follow different routes upon further cooling. In the $J_1$-$J_2$ model, two-thirds of the moments freeze into clockwise or counterclockwise hexagonal rings, while the remaining third stay disordered and contribute a residual entropy of 0.231 $k_B$ per spin [20]. In the $J_1$-$J_{DD}$ model, by contrast, cooling first orders the magnetic charges rather than the spins: positive and negative charges alternate on the two triangular sublattices while the spins keep fluctuating, leaving a residual entropy of 0.108 $k_B$ per spin (the Ice II regime in Fig. 2(a)) [24].

At the lowest temperatures, both models converge on the $\sqrt{3} \times \sqrt{3}$ long-range-ordered (LRO) ground state of kagome spin ice—an alternating array of clockwise and counterclockwise spin hexagons [25]. Refined studies further clarified the critical behavior of the two pathways: the $J_1$-$J_2$ order is reached through a floating Berezinskii–Kosterlitz–Thouless (BKT) region bounded by two BKT transitions, whereas the charge-ordered state of the $J_1$-$J_{DD}$ model is bounded by an Ising transition at high temperature and a three-state Potts transition at low temperature [23-27]. The complex order parameter, $M = \frac{1}{N} \sum_{i=1}^{N} \sigma_i \exp(i\vec{Q} \cdot \vec{r}_i)$, where $\vec{Q} = (4\pi/3, 0)$ and $N$ is the number of spins, is introduced to understand ordered phases. As depicted in Fig. 1(c), the ground-state complex order parameter $M = |M|e^{i\phi}$ forms six equally spaced discrete points in the complex plane with phases $\phi = n\pi/3$ ($n = 0$ to $5$), in agreement with the six-state clock model [23-27].

Experimentally, kagome spin ice states have been realized in artificial spin ice systems, arrays of nanoscale islands of ferromagnetic metals or alloys, whose elongated shape pins each moment along the island's long axis, so that each island behaves as an Ising spin [Fig. 2(c)] [28-33]. However, the Curie temperatures of these ferromagnets lie far above room temperature, and the island scale is vastly larger than an atomic spin; artificial kagome spin ice therefore cannot reach the thermodynamic limit, making it challenging to explore the rich phase diagram of spin ice [31-32]. Additionally, following the pyrochlore spin-ice materials, the search for kagome spin ice has been extended to frustrated magnetic insulators. A representative case is the tripod-kagome compound $Dy_3Mg_2Sb_3O_{14}$, which hosts $Dy^{3+}$ kagome layers [34-35]. Specific heat measurements reveal a magnetic transition near 0.3 K, attributed by powder neutron diffraction to magnetic-charge ordering, yet no long-range spin order of the kagome spin ice is observed down to 0.03 K [35].

Recently, it has been demonstrated that the frustrated intermetallic HoAgGe stands as a faithful solid-state realization of kagome spin ice [36-49]. The strong local easy-axis anisotropy, together with ferromagnetic nearest-neighbor coupling of the $Ho^{3+}$ moments in HoAgGe, leads to the ice rules on a distorted kagome lattice formed by Ho atoms in each (001) plane. The kagome ice rules in HoAgGe are also consistent with the various phases accessed by varying the magnetic field and temperature. Multidimensional experimental characterizations spanning neutron scattering, magnetometry, thermodynamics, and electronic transport, combined with Monte Carlo simulations, have revealed a rich spectrum of magnetic ordering behaviors and exotic properties in the kagome spin ice HoAgGe.

The remainder of this review is organized as follows. Section 2 elucidates the zero-field realization of kagome spin ice in HoAgGe. Section 2.1 summarizes the crystal structure, magnetic transitions, and crystal-field physics. Section 2.2 traces the multistage ordering sequence resolved by spin-polarized diffuse neutron scattering. Section 2.3 presents the Monte Carlo and scaling analyses that place the transition in the 3D XY universality class. Section 2.4 then focuses on macroscopic responses of the TRS-breaking phases, and reveals the unusual finite and hysteretic nonlinear magnetic susceptibility. Section 3 turns to the magnetic-field-tuned phase diagram. Section 3.1 describes the fractional magnetization plateaus and the magnetic structures refined within them under H//*b*; Section 3.2 collects the transport response, namely the anomalous and topological Hall contributions and the second-order transverse conductivity; Section 3.3 then shows transport response resolves a degeneracy that magnetometry cannot detect, and extends the comparison to other kagome antiferromagnets. Section 4 with a summary, a comparison of HoAgGe with the other systems, and an outlook on the kagome spin ice.

# 2. Realization of kagome spin ice state in HoAgGe

## 2.1 Crystal structure, magnetic transitions and CEF effects

HoAgGe is one of the ZrNiAl-type intermetallics with space group P-62m, which is non-centrosymmetric. Ho atoms form a distorted kagome lattice in the *ab* plane, in which the two types of triangles that constitute an ideal kagome structure oppositely rotate around the *c*-axis by approximately 15.58° [Fig. 3(a)]. The rotation breaks the spatial inversion symmetry of a single kagome layer, although it does not change the space group of the 3D crystal [50-51].

At lower temperatures, the magnetic susceptibility $\chi(T)$ for H//*b* under 500 Oe exhibits a relatively sharp peak at 11.6 K (denoted as $T_2$) and another broad inflection at ~7 K (denoted as $T_1$), which are more clearly seen in the plot of the temperature derivative of $\chi(T)$ [Fig. 3(b)]. Similar behaviors are also observed for H//*a*, whereas for H//*c*, $\chi(T)$ monotonically increases with decreasing temperature [37]. The specific heat and resistivity measurements also exhibit multiple metamagnetic transitions for in-plane fields and a strong in-plane anisotropy between the *a* and *b* axes, whereas no metamagnetic transition occurs for the *c*-axis field [49]. The results for H//*c* confirm that the Ho spins in HoAgGe are constrained in the *ab* plane. The zero-field magnetic specific heat of HoAgGe exhibits a sharp peak at $T_2$, corresponding to distinct magnetic ordering transitions [Fig. 3(c)]. The broad peak around 26 K is a Schottky anomaly arising from crystal electric field (CEF) splitting. The magnetic entropy increases gradually with temperature and approaches $R\ln17$ above 100 K, in full agreement with the degeneracy of the $^5I_8$ multiplet of free $Ho^{3+}$ ions. Given the local orthorhombic symmetry (point group $C_{2v}$) at the Ho sites in HoAgGe, the CEF splits the 17-fold multiplet of non-Kramers $Ho^{3+}$ ions into 17 singlets.

Inelastic neutron scattering (INS) is the most powerful technique for directly probing CEF energy levels, as it directly reflects the coupling between the spin system and the CEF. In INS measurements performed at 10 K [52-55], well-defined, Q-independent CEF excitations emerge in the energy range of 4-6 meV at 10 K. A complete CEF Hamiltonian is obtained by fitting combined INS spectra and high-temperature magnetic specific heat data. Among the 17 CEF energy levels, the four levels with energies below 1 meV are the dominant contributors to the low-temperature magnetic behavior, exhibiting Ising-type anisotropy with a much larger induced moment along the local Ising axis than along the two perpendicular directions [Fig. 3(d)]. Raman spectroscopy combined with first-principles phonon calculations has revealed a finite spin-phonon coupling in HoAgGe: the low-energy phonon modes soften slightly below $T_2$ and harden again below $T_1$, while a high-energy mode near 185 $cm^{-1}$ with $E'$ symmetry shows a Fano line shape indicative of electron-phonon coupling [46].

## 2.2 Multistage ordering behavior under changing temperature

Single-crystal neutron diffraction and polarized neutron diffuse scattering serve as complementary probes for resolving the static long-range order and short-range fluctuating spin correlations in HoAgGe. Elastic neutron diffraction detects discrete magnetic Bragg peaks, enabling precise determination of magnetic propagation vectors, magnetic space groups (MSGs), and the spatial orientation of ordered magnetic moments [56-57]. Spin-polarized diffuse neutron scattering, performed via spin-flip (SF) and non-spin-flip (NSF) measurements, can quantitatively isolate magnetic scattering components and comprehensively map the diffuse scattering intensity distribution in reciprocal space, thereby revealing the spatial extent and correlation pattern of spin correlations [58-59]. With neutron dipole moments polarized along the *c*-axis of the HoAgGe crystal, aside from any nuclear contributions, the SF channel is related to the *ab*-plane magnetization components dominated by the in-plane Ising spins.

Single-crystal neutron diffraction reveals that below $T_2$, magnetic Bragg peaks emerge at the reciprocal lattice point (1/3, 1/3, 0), indicating an in-plane $\sqrt{3}\times\sqrt{3}$ magnetic unit cell. The MSG is identified as $P\text{-}6'm2'$, with three nonequivalent Ho sites below $T_2$. The states break lattice translation symmetry and TRS below $T_2$.

Below $T_1$, the system enters the fully ordered ground state, and the magnetic structure is shown in Fig. 4(a). The three nonequivalent Ho sites in each triangle obey the " two-in-one-out or one-in-two-out " ice rule, and there is one magnetic charge per triangular plaquette. The ground state includes alternating clockwise and counterclockwise hexagons of spins, in exact agreement with the $\sqrt{3} \times \sqrt{3}$ ground state predicted by classical kagome spin ice theory. In the ground state, the neutron diffuse scattering map shows only Bragg peaks at the $K$ point of the first Brillouin zone, which corroborates the fully ordered ground state from the perspective of spin fluctuations.

In the intermediate temperature regime between $T_1$ and $T_2$ (exemplified by measurements at 10 K), the system enters the partially ordered kagome ice II (KII) phase. Single-crystal neutron diffraction results show that the magnetic scattering intensity at all nuclear Bragg points (e.g., $(2, -1, 0)$) is nearly zero, indicating that the sum of the ordered magnetic moments from the three nonequivalent Ho sites equals zero. Meanwhile, magnetic Bragg peaks at $(1/3, 1/3, 0)$ are already present, confirming the form of a long-range static magnetic ordered component. The polarized neutron diffuse scattering map at 10 K is presented in Fig. 4(e). Sharp magnetic Bragg peaks persist at the K points, consistent with the single-crystal diffraction results. Meanwhile, the triangular shape of the diffuse pattern emerges around the $K$ points, indicating that the system hosts abundant short-range spin and magnetic charge fluctuations, and the fluctuating spins still obey the kagome ice rule [24-25]. Therefore, only partial long-range spin order is established in this temperature regime, while magnetic charges exhibit short-range fluctuations [20,60].

Upon warming above $T_2$, 15 K, the magnetic Bragg peaks vanish completely, and the triangular shape of the diffuse pattern still persists around the $K$ points. The system exhibits no long-range magnetic order and is macroscopically paramagnetic, yet short-range spin correlations constrained by the ice rules have already formed [24-25]. This ice-rule-correlated paramagnetic phase is termed kagome ice I (KI). Monte Carlo simulations based on a classical spin model also reveal a similar pattern in the KI phase.

## 2.3 Monte Carlo simulation and scaling analysis

Based on the in-plane magnetic interaction framework of HoAgGe, a 2D classical Ising kagome spin ice model is established, incorporating the nearest-neighbor coupling $J_1$, second-nearest-neighbor exchange couplings $J_2$ and $J_4$ split by the rotation of the triangular plaquettes, the third-nearest-neighbor exchange $J_3$, and magnetic dipolar interactions [37]. Monte Carlo (MC) simulations of this 2D model demonstrate that the system evolves from the paramagnetic state to the ordered ground state via two Berezinskii-Kosterlitz-Thouless (BKT) transitions, with a floating BKT critical region featuring emergent U(1) symmetry. Given that the interlayer distance of HoAgGe exceeds the intralayer nearest-neighbor distance but is smaller than the intralayer second-nearest-neighbor distance, and the RKKY nature of magnetic interactions, the interlayer exchange coupling $J_c$ is expected to fall between $J_1$ and $J_2$, and critically influence the critical behavior of the 3D system.

Based on the 2D kagome spin ice model incorporating multi-nearest-neighbor exchange and dipolar interactions, the 3D spin ice model is constructed by introducing a ferromagnetic interlayer exchange coupling $J_c$. The 3D MC simulation results agree well with experimental measurements, where the sharp specific heat peak at $T_2$ exhibits obvious system-size dependence, corresponding to a second-order thermodynamic phase transition; the broad specific heat anomaly at $T_1$ barely varies with system size, which does not satisfy the finite-size scaling signature of second-order phase transitions [Fig. 5(e)]. The magnetic entropy per spin decreases gradually with the emergence of short-range ice correlations in the high-temperature regime, drops quickly at $T_2$, and tends toward zero below $T_1$. The histogram complex-order parameter $M$ distributions from 3D MC simulations at different temperatures reveal that slightly below $T_2$, it is distributed around a circle centered at the origin with nonuniform density, distinct from the emergent U(1) symmetry in the 2D model. As temperature decreases, the circle falls into one of the six maximum regions in the clock phase under the effect of weak sixfold anisotropy, and eventually collapses to the six sharp peaks, as shown in Fig. 5(a-d).

Finite-size scaling analysis of the simulated specific heat data for various lattice sizes is performed using the standard critical exponents of the 3D XY model, $\alpha = -0.02$ and $\nu = 0.67$ [61-63]. The data for all system sizes collapse onto a single universal curve, quantitatively confirming that the $T_2$ transition falls into the 3D XY universality class. Besides, the fit of the (1/3, 1/3, 0) magnetic neutron peak yields a critical exponent $\beta \sim 0.342(5)$ in a temperature window very close to $T_2$ [Fig. 6(a)]. This value is nearly consistent with the theoretical value $\beta = 0.3485$ for the 3D XY model, providing direct experimental quantitative support for the universality class assignment of the transition.

The sixfold anisotropy in the 3D XY model is a dangerously irrelevant operator in the renormalization group sense. In paramagnetic phase, its effect is negligible and does not alter the universality class of the transition, such that the transition at $T_2$ exhibits canonical 3D XY critical behavior. Upon entering the ordered phase, however, this anisotropy becomes progressively relevant and dominates the low-energy physics, gradually pinning the discrete phase of the order parameter and driving the fluctuating magnetic charges to freeze out. Since this process does not involve any additional spontaneous symmetry breaking, $T_1$ does not correspond to a thermodynamic phase transition but rather to a gradual crossover associated with magnetic charge ordering [39].

HoAgGe adds a metallic kagome-spin-ice member to the 3D XY universality class, whose best-known representative is the superfluid transition of $^4He$ at 2.17 K [64-69]. This class is defined by a two-component order parameter with O(2) symmetry, realized in $^4He$ by the complex superfluid wavefunction, whose amplitude and phase serve as order-parameter variables. At the $\lambda$ point the specific heat remains finite, with a small negative exponent, and this transition has furnished stringent tests of critical-phenomena theory. HoAgGe realizes the same class although a sixfold anisotropy acts on its order parameter and is dangerously irrelevant at the critical point, with an emergent U(1) symmetry at $T_2$. HoAgGe therefore adds a new member to the family of 3D XY universality, providing a phase transition at higher temperature in this class.

## 2.4 Nonlinear magnetic susceptibility in kagome spin ice

Since the ground state and KII have the same symmetry and, in particular, both break TRS, they should have similar time-reversal-odd response functions. Based on the neutron-determined MSG P-6'm2' for both the ground state and the KII phase, tensor symmetry analysis demonstrates that the nonlinear magnetic susceptibility $\chi^{(1)} = \mathrm{d}^2M/\mathrm{d}H^2$ can be nonvanishing despite a vanishing net magnetization. The system hosts only a single nonvanishing nonlinear susceptibility component, $\chi^1_{bbb}$, meaning a finite nonlinear response occurs exclusively when the magnetic field is applied along the *b*-axis. For fields aligned along the *a*-axis, $\chi^1_{aaa} = 0$ and no nonlinear signal is observable [70-72].

The microscopic origin of the nonlinear magnetic susceptibility is directly linked to the constraints imposed by the kagome ice rule on low-energy excitations. For a classical Ising spin system, the nonlinear response is proportional to the third-order correlation function of spin fluctuations. Since the spin excitations in HoAgGe must obey the ice rule, there exist six one-spin-flip excited states within one magnetic unit cell from the ground state. By counting the net spin vector of all these excited states, one finds that the third-order correlation function along the *b*-axis is nonzero, whereas that along the *a*-axis vanishes by symmetry. For the time-reversal partners, the net spin vectors reverse sign simultaneously, leading to opposite signs of the nonlinear susceptibility.

The analysis is confirmed by the magnetometry as well as magnetostriction measurements under varying H//*b* around zero field. Figures 6(c-e) summarize field- and temperature-dependent magnetization $M$, its derivative $\mathrm{d}M/\mathrm{d}H$ and second derivative $\mathrm{d}^2M/\mathrm{d}H^2$ data. At zero field, the net magnetization M remains zero, consistent with the antiferromagnetic (AFM) nature of the ground state. However, pronounced hysteretic behavior is observed in $M$, $\mathrm{d}M/\mathrm{d}H$, and $\mathrm{d}^2M/\mathrm{d}H^2$ curves below 10 K, particularly with $\chi^{(1)}$ having finite values at zero field. The coercive field of this hysteresis decreases monotonically with increasing temperature and vanishes completely above $T_2$. The appearance of the $M(H)$ hysteresis below $T_2$ is critically connected to the zero-field $\chi^{(1)}$ since such a nonlinear susceptibility breaks the degeneracy of the two TRS partners of the ground state under a weak magnetic field H//*b* [73-84]. $\chi^{(1)}$ vanishes identically under H//*a* at zero field. Magnetostriction measurements [85-86] reveal that the field derivative of the relative length change $\Delta L/L$ and its field derivative $\mathrm{d}(\Delta L/L)/\mathrm{d}H$, i.e., magnetostriction $\lambda_\mathrm{b}$, along the *b*-axis also exhibits nearly identical hysteretic signature, as shown in Fig. 6(f-g). These experimental results indicate that, despite the vanishing net magnetization, the system already exhibits broken TRS at zero field, and that the nonlinear magnetic susceptibility can distinguish and select the two time-reversal partners.

# 3. Magnetic structure and electronic transport response under field

## 3.1 Magnetic structure evolution under H//*b*

Under an in-plane magnetic field, HoAgGe exhibits a rich sequence of step-like magnetization plateaus. At low temperatures with H//*b*, the system develops successive 1/6, 1/3, 2/3, and 5/6 plateaus before reaching full saturation at approximately 3.2 T [Fig. 7(a)]. The evolution of magnetic plateaus under H//*b* is shown in the phase diagram in Fig. 6(b). The metamagnetic transitions result from the competition between the external magnetic field and the weaker, further than nearest-neighbor couplings. Specifically, the nearest-neighbor exchange, as the dominant interaction, ensures that the system obeys the ice rules within the entire magnetic field. The weaker, further than nearest-neighbor couplings introduce fine energetic differentiation among distinct spin configurations. The balance between these weaker couplings and the external field energy determines the critical fields of each successive metamagnetic transition, ultimately giving rise to a series of fractional magnetization plateaus [37].

The field-dependent magnetic structures are refined from neutron scattering experiments. Figure 7(b) displays the neutron-scattering integrated intensities of the magnetic peaks at (–1/3, 2/3, 1) and (1/3, 4/3, 1) under H//*b* at 4 K. The intensity suddenly changes at the metamagnetic transitions, suggesting the shrinking of the magnetic unit cell in field. The magnetic field breaks the threefold rotational symmetry and turns the ground state MSG $P\text{-}6'm2'$ into $Am'm2'$, with the nine Ho moments in the $\sqrt{3}\times\sqrt{3}$ unit cell forming six nonequivalent groups [Fig. 7(c)]. The magnetic structures corresponding to each magnetization plateau are derived by flipping a fraction of Ho spins from the zero-field ground state, and all configurations comply with the kagome ice rule, as shown in Fig. 7(c-e). In the high-field saturated state, the magnetic unit cell becomes identical to the structural unit cell with a magnetic wavevector $k = 0$, and has the largest possible net moment allowed by the ice rule.

## 3.2 Electronic transport properties

The distorted kagome lattice, in which the two types of triangles rotate in opposite directions, breaks inversion symmetry and splits the doubly degenerate Dirac cone into a pair of Weyl cones [Fig. 8(a)]. In electronic transport measurements, the Hall resistivity $\rho_{yx}(H)$ below $T_2$ exhibits a pronounced dependence on the applied magnetic field along the *a* and *b* axes. The anomalous Hall contribution yields a large anomalous Hall conductivity (AHC) of about 1110 $\Omega^{-1}cm^{-1}$ at 2 K and about 2250 $\Omega^{-1}cm^{-1}$ at 12 K with H//*a* and I//*c*, as shown in Fig. 8(b). From the scaling-law fit, an intrinsic AHC of about 700 $\Omega^{-1}cm^{-1}$ is obtained below $T_2$, surpassing the known AFM systems and comparable to ferromagnetic (FM) systems [Fig. 8(d)]. DFT calculations show that the Weyl points induced by the external magnetic field lie near the Fermi level and generate a nonvanishing Berry curvature, which is the origin of this large intrinsic AHC. In addition, below $\mu_0H < 3.4$ T, after subtracting the ordinary and anomalous Hall contributions, an additional "hump" feature is observed, that is topological Hall effect (THE). The maximum topological Hall resistivity of about 1.6 $\mu\Omega$ cm is observed at 2.0 K in a field of about 3 T, as shown in Fig. 8(c) [43].

In addition to linear transport behavior, second-order nonlinear responses are observed in HoAgGe. As shown in Fig. 8(e), with an alternating current flowed along the *b*-axis, the second-harmonic ($2\omega$) component of the transverse voltage is measured along the *c*-axis, and the nonlinear transverse conductivity signal is proportional to the square of the current density. Below $T_1$, the second-order signal is significantly enhanced [41]. Both the nonlinear magnetic susceptibility and the nonlinear transverse conductivity can be deduced from symmetry analysis based on the MSG $P\text{-}6'm2'$, which is established to be the relevant symmetry below $T_2$ in HoAgGe [37, 39, 40, 41]. Consequently, experimental confirmation—ideally via high-resolution transport measurements on fine structured devices—is essential to determine whether a finite nonlinear transverse conductivity emerges below $T_2$, analogous to the observed nonlinear magnetic susceptibility.

## 3.3 Time-reversal-like degeneracy with different AHE and MR size

With the magnetic field applied along the *a* and *b*-axis, the Hall and magnetoresistance (MR) curves exhibit pronounced hysteresis at the 1/3 and 2/3 plateaus at low temperatures, and the hysteresis persists through the whole plateaus, whereas indiscernible hysteresis is observed in the magnetization curves, as shown in Fig. 9(b-c). The hysteretic behavior of the Hall and MR signals, together with the same critical field values of the metamagnetic transitions at the two halves of the hysteresis loop, strongly indicates the existence, of at least two degenerate states with the same magnetization on each plateau at low temperatures.

In the low-temperature magnetic field regime corresponding to the 1/3 plateau, the spin configurations satisfying the ice rule and the $\sqrt{3}\times\sqrt{3}$ magnetic unit cell are not unique. Single-crystal neutron diffraction refinement resolves two independent magnetic ordered states, $S_{1/3}$ and $S'_{1/3}$ [Fig. 9(a)]. Both states yield identical refinement factors, and feature strictly equivalent magnetic moment magnitudes, local easy-axis orientations at each Ho site, as well as exactly equal net magnetization. The two states can be visualized as a 6-spin ring with opposite chiralities (or toroidal moments) enclosed in a larger 3-spin triangle in a two-in-one-out state [87]. Classical spin calculations including up to fourth-nearest-neighbor exchange, dipolar interactions, symmetry-allowed Dzyaloshinskii-Moriya interaction and canting verify strict energy degeneracy of the two chiral configurations. They cannot be made equivalent by any symmetry operation in their MSG Am'm2', representing a pair of nearly degenerate states arising from geometrical frustration and lattice distortion.

Combined with symmetry analysis, it is established that the operator $\mathcal{X}$ connecting the $S_{1/3}$ and $S'_{1/3}$ states can be expressed as $R_b^{\pi}\mathcal{D}$, where the operator $R_b^{\pi}$ corresponds to a conventional $\pi$ rotation of both orbital and spin degrees of freedom about the *b*-axis, and operator $\mathcal{D}$ is a specialized operator that reverses the nontrivial distortion of the kagome lattice while leaving the spin configuration unchanged. Minimal tight-binding model calculations demonstrate that the $S_{1/3}$ and $S'_{1/3}$ states possess time-reversal-like degeneracy and exhibit identical band structures. Since operator $\mathcal{D}$ is not equivalent to a standard MSG operation, the two states are not symmetry-constrained to share identical transport properties. Specifically, differences in the geometric properties of the Bloch wavefunctions give rise to distinct Berry curvatures, which result in different magnitudes of the AHE, orbital magnetization, linear magnetoconductivity, and other related physical quantities. This is different from time-reversal-related states in noncollinear antiferromagnets, where the AHE of the two time-reversal partners has opposite signs but the same size [88-98].

The hysteresis in the AHE reflects the kinetic path selection among the nearly degenerate states, rather than originating from a thermodynamic phase transition. The different kinetic paths for increasing and decreasing fields lead to the selective occupation of different states. After zero-field cooling, the field sweep shows almost no hysteresis, when the field is increased from the zero-field ground state into the plateau, the system naturally evolves into the lower-energy state. After high-field cooling, the field sweep shows pronounced hysteresis, when the field is decreased from the saturated state into the plateau, the system kinetically favors the higher-energy state. As the temperature increases, thermal activation allows the system to overcome the barriers between states, and the hysteresis loop disappears.

This behavior is not peculiar to HoAgGe. Quite recently, it has also been observed in the kagome antiferromagnet $Ce_3MgBi_5$, in which the Ce moments lie in the *ab* plane, as in HoAgGe. Structurally, $Ce_3MgBi_5$ ($P6_3/mcm$) has zigzag Ce chains along *c*-axis, with adjacent kagome layers rotated by 180° rather than stacked in register [99-101]. Antiferromagnetic order sets in at 4.5 K, and the neutron diffraction resolves its zero-field ground state as a coexistence of all-in–all-out and two-in-one-out/one-in-two-out motifs [101], rather than kagome spin ice state, as shown in Fig. 10(c). The magnetization curves exhibit 1/3 and 1/2 magnetization plateaus with no hysteresis for H//*b* [Fig. 10(b)]. While the Hall and MR curves display obvious hysteresis at the 1/2 plateau, indicating the existence of degenerate states with the same net magnetization but different electronic transport properties. Based on the above symmetry analysis and operations, the electronic transport and magnetic responds at 1/2 magnetization plateau are attributed to clockwise and counterclockwise toroidal states that carry opposite Berry curvature. In $Ce_3MgBi_5$, however, the 180° stacking makes $\mathcal{D}$ map one sublattice onto the other, so that $\mathcal{D}$ cancels when both sublattices share the same chirality. The absence of hysteresis at 1/3 and its appearance at 1/2 are thus interpreted as evidence that the sublattices switch from the same chirality to opposite chirality [100].

# 4. Conclusion and perspectives

We compare the magnetic structures, magnetic properties, and transport responses among HoAgGe, spin ice, artificial kagome spin ice, and kagome frustrated antiferromagnets in Table 1. As a faithful solid-state realization of kagome spin ice, HoAgGe combines a long-range-ordered kagome-ice ground state, metallic conduction, and a series of fractional magnetization plateaus, providing an ideal platform for studying the ground-state properties and field-induced phase transitions of kagome spin ice, the coupling between ice rules and conduction electrons. We have reviewed the current research of kagome spin ice HoAgGe. During zero-field cooling, the system undergoes a phase transition in the 3D XY universality class from the KI phase with short-range ice correlations into the partially ordered KII phase. The KII phase consists of “divergence-free” ordered spin triads, with a zero net average magnetic charge on the triangular plaquette, while magnetic charges continue to fluctuate. Through a gradual charge-ordering crossover, the system eventually enters the kagome spin ice state. This symmetry-breaking pathway differs from that of theoretical kagome spin ice models, revealing novel frustrated magnetism arising from the cooperative effects of lattice distortion, 3D interlayer exchange coupling, and geometric frustration. The discovery of the 3D XY universality in HoAgGe links frustrated magnetic systems with the superfluid transition of $^4He$.

The ground state and KII both break TRS. Compared with the metallic noncollinear antiferromagnets $Mn_3X$ ($X$ = Ir, Pt, Sn, Ge) and $Mn_3NiN$, in which the TRS-breaking order shows up as a weak magnetization and an anomalous Hall effect much as in a ferromagnet [85-92], HoAgGe belongs to a different category. The linear responses that a ferromagnet would display vanish here, and yet the two time-reversal partners still exhibit different nonlinear responses, allowing them to be distinguished and switched by external means. Such a functionality can potentially be exploited for information technology applications based on frustrated spin systems, which two partners could in principle encode a binary information unit that is selected by the field path and read out through the nonlinear magnetic response.

Electronic transport measurements demonstrate that HoAgGe hosts a large intrinsic AHC, comparable to those reported for other typical AFM systems, such as $Mn_3Sn$ [92] and $Mn_3Ge$ [97]. The AHE unveils time-reversal-like degeneracy in the 1/3 and 2/3 plateau state of HoAgGe, indicating that transport measurements hold prominent potential for distinguishing hidden symmetries in metallic frustrated spin systems.

Current characterizations based on neutron scattering, thermodynamics, and macroscopic transport have established a basic physical framework for the magnetic ordered states of HoAgGe. However, there are still many issues that require further detailed investigation. As shown in Fig. 3(d), the ordered moments at 1.5 K are not strictly Ising: besides the $z$ component, a finite component persists in the local $xy$ plane. Of the 17 CEF singlets of $Ho^{3+}$, four lie below 1 meV. The magnetic entropy has already reached $1.248R$ at $T_2$ (see Fig. 3(c)), above the $R\ln2$ available to an effective spin-1/2 doublet. A complete understanding of the entropy data awaits a full quantum mechanical description of the system. The deviation from an ideal spin-1/2 system can also lead to stronger quantum fluctuations, as in the cases of $Tb_2Ti_2O_7$ [102] and $Tb_2Sn_2O_7$ [103]. The low-energy excitation and whether quantum fluctuations survive in kagome spin ice HoAgGe remain to be answered by single-crystal INS. Besides, MC simulations indicate that the complex order parameter distributes over a circle rather than taking a single clock orientation, and the slow ordering of the divergence channel below $T_2$, which is associated with the dangerously irrelevant sixfold anisotropy [39], calls for real-space imaging of the domains and of their relaxation dynamics near the transition. In summary, recent advances in the HoAgGe system have not only deepened our understanding of kagome-lattice spin ice physics, but also highlighted the promise of geometrically frustrated spin systems for emerging information technologies.

# Acknowledgements

The authors would like to thank Hua Chen, Vaclav Petříček, Kate A. Ross, Gerrit Günther, Margarita Russina, Vladimir Hutanu, Matthias J. Gutmann, Thomas Mueller, Yixi Su, Chen Tang, Changqing Jin, Oleg Tchernyshyov, Yuan Wan, Shoushu Gong, Jianhui Xu, Zheng Deng, Xiancheng Wang, Jie Shen, Huifen Ren and Shaokui Su for helpful discussions as well as experimental and theoretical support.

The work was supported by the Beijing Natural Science Foundation (Grant No. JQ24012), National Key R&D Program of China (Grants No. 2023YFA1406003), National Natural Science Foundation of China (Grants No. 12274015, No. 12474139, and No. 12674177), and the Fundamental Research Funds for the Central Universities. The work in Augsburg was supported by the German Research Foundation (DFG) through TRR360 (Project No. 492547816). The authors gratefully acknowledge the scientific and technical support from the Joint Laboratory for Extreme-Condition Physics, Analysis & Testing Center, Beihang University. A portion of this work was carried out at the Synergetic Extreme Condition User Facility (SECUF, https://cstr.cn/31123.02.SECUF).

# References

[1] Squires G L 2012 *Introduction to the Theory of Thermal Neutron Scattering*, 3rd edn. (Cambridge: Cambridge University Press) pp. 1-24

[2] Shirane G, Shapiro S M, and Tranquada J M 2002 *Neutron Scattering with a Triple-Axis Spectrometer: Basic Techniques* (Cambridge: Cambridge University Press) pp. 1-54.

[3] Furrer A, Mesot J, and Strässle T 2009 *Neutron Scattering in Condensed Matter Physics* (Singapore; Hackensack: World Scientific) pp. 7-23, 123-160

[4] Zaliznyak I A, and Tranquada J M 2015 Neutron Scattering and Its Application to Strongly Correlated Systems. In A. Avella & F. Mancini (Eds.), *Strongly Correlated Systems* (Vol. 180) (Berlin, Heidelberg: Springer), pp. 205-235

[5] Yusuf S M, and Kumar A 2017 *Appl. Phys. Rev.* **4** 031302

[6] Balents L 2010 *Nature* **464** 199

[7] Broholm C, Cava R J, Kivelson S A, Nocera D G, Norman M R, and Senthil T 2020 *Science* **367** eaay0668

[8] Harris M J, Bramwell S T, McMorrow D F, Zeiske T, and Godfrey K W 1997 *Phys. Rev. Lett.* **79** 2554

[9] Ramirez A P, Hayashi A, Cava R J, Siddharthan R, and Shastry B S 1999 *Nature* **399** 333

[10] Bramwell S T and Gingras M J P 2001 *Science* **294** 1495

[11] Castelnovo C, Moessner R, and Sondhi S L 2008 *Nature* **451** 42

[12] Pauling L 1935 *J. Am. Chem. Soc.* **57** 2680

[13] Morris D J P, Tennant D A, Grigera S A, Klemke B, Castelnovo C, Moessner R, Czternasty C, Meissner M, Rule K C, Hoffmann J U, Kiefer K, Gerischer S, Slobinsky D, and Perry R S 2009 *Science* **326** 411

[14] Fennell T, Deen P P, Wildes A R, Schmalzl K, Prabhakaran D, Boothroyd A T, Aldus R J, McMorrow D F, and Bramwell S T 2009 *Science* **326** 415

[15] Xie M T, Zhuo W Z, Cai Y Z, Zhang Z, and Zhang Q M 2024 *Chinese Phys. Lett.* **41** 117505

[16] Wang X, Zhu F F, Braden M, Schmalzl K, Schmidt W, Meven M, Feng E X, Zhu Y H, Bertin A, Steffens P, and Su Y X 2026 *Chinese Phys. Lett.* **43** 050706

[17] Tabata Y, Kadowaki H, Matsuhira K, Hiroi Z, Aso N, Ressouche E, and Fak B 2006 *Phys. Rev. Lett.* **97** 257205

[18] Fennell T, Bramwell S T, McMorrow D F, Manuel P, and Wildes A R 2007 *Nat. Phys.* **3** 566

[19] Turrini A A, Harman Clarke A, Haeseler G, Fennell T, Wood I G, Henelius P, Bramwell S T, and Holdsworth P C W 2022 *Phys. Rev. B* **105** 094403

[20] Wills A S, Ballou R, and Lacroix C 2002 *Phys. Rev. B* **66** 144407

[21] Möller G and Moessner R 2009 *Phys. Rev. B* **80** 140409

[22] Chern G W, Mellado P, and Tchernyshyov O 2011 *Phys. Rev. Lett.* **106** 207202

[23] Chern G W and Tchernyshyov O 2012 *Phil. Trans. R. Soc. A* **370** 5718

[24] Anghinolfi L, Luetkens H, Perron J, Flokstra M G, Sendetskyi O, Suter A,

Prokscha T, Derlet P M, Lee S L, and Heyderman L J 2015 *Nat. Commun.* **6** 8278

[25] Canals B, Chioar I A, Nguyen V D, Hehn M, Lacour D, Montaigne F, Locatelli A, Mentes T O, Burgos B S, and Rougemaille N 2016 *Nat. Commun.* **7** 11446

[26] Wang Y, Humeniuk S, and Wan Y 2020 *Phys. Rev. B* **101** 134414

[27] Su W Y, Hu F, Cheng C, and Ma N S 2023 *Phys. Rev. B* **108** 134422

[28] Wang R F, Nisoli C, Freitas R S, Li J, McConville W, Cooley B J, Lund M S, Samarth N, Leighton C, Crespi V H, and Schiffer P 2006 *Nature* **439** 303

[29] Qi Y, Brintlinger T, and J. Cumings 2008 *Phys. Rev. B* **77** 094418

[30] Mengotti E, Heyderman L J, Rodríguez A F, Nolting F, Hügli R V, and Braun H B 2011 *Nat. Phys.* **7** 68

[31] Zhang S, Gilbert I, Nisoli C, Chern G W, Erickson M J, O’Brien L, Leighton C, Lammert P E, Crespi V H, and Schiffer P 2013 *Nature* **500** 553

[32] Nisoli C, Moessner R, and Schiffer P 2013 *Rev. Mod. Phys.* **85** 1473

[33] Branford W R, Ladak S, Read D E, Zeissler K, and Cohen L F 2012 *Science* **335** 1597

[34] Dun Z L, Trinh J, Li K, Lee M, Chen K W, Baumbach R, Hu Y F, Wang Y X, Choi E S, Shastry B S, Ramirez A P, and Zhou H D 2016 *Phys. Rev. Lett.* **116**, 157201

[35] Paddison J, Ong H S, Hamp J O, Mukherjee P, Bai X J, Tucker M G, Butch N P, Castelnovo C, Mourigal M, and Dutton S E 2016 *Nat Commun* **7** 13842

[36] Morosan E, Bud’ko S L, Canfield P C, Torikachvili M S, and Lacerda A H 2004 J. *Magn. Magn. Mater.* **277** 298

[37] Zhao K, Deng H, Chen H, Ross K A, Petříček V, Günther G, Russina M, Hutanu V, Gegenwart P 2020 *Science* **367** 1218

[38] Zhao K, Tokiwa Y, Chen H, and Gegenwart P 2024 *Nat. Phys.* **20** 442

[39] Zhao K, Deng H, Chen H, Ma N, Oefele N, Guo J, Cui X, Tang C, Gutmann M J, Mueller T, Su Y, Hutanu V, Jin C Q, and Gegenwart P 2026 *Phys. Rev. X* **16** 021043

[40] Kirikoshi A and Hayami S 2025 *Phys. Rev. B* **111** L201112

[41] Miyamoto T, Shimozawa M, Hosoi S, Yatsushiro M, Izawa K, Ōnuki Y, Aoki D, and Hayami S 2025 *Phys. Rev. Lett.* **135** 076502

[42] Li N, Huang Q, Yue X Y, Guang S K, Xia K, Wang Y Y, Li Q J, Zhao X, Zhou H D, and Sun X F 2022 *Phys. Rev. B* **106** 014416

[43] Roychowdhury S, Kartik S, Sukriti S, Walter S,Yang Z, Jonathan N, Maia G V, Chandra S, and Claudia F 2024 *Proc. Natl. Acad. Sci. U.S.A.* **121** 01970

[44] Deng H B, Yang T, Liu G, Liu L, Zhao L, Wang W, Li T, Song W, Neupert T, Liu X R, Shao J, Zhao Y Y, Xu N, Deng H, Huang L, Zhao Y, Zhang L, Mei J W, Wu L, He J, Liu Q, Liu C, and Yin J X 2024 *Phys. Rev. Lett.* **133** 046503

[45] Bhandari H, Chang P H, Regmi R B, Márkus B G, Forró L, Mitchell J F, Mazin I I, and Ghimire N J 2025 *Commun. Mater.* **6** 52

[46] Wu S, Zhao L, Song W, Tan M, Jin F, Ying T, Yin J X, and Zhang Q 2025 *Phys. Rev. B* **111** 125116

[47] Schilberth F, DeFreitas L, Zhao K, LeMardelé F, Mohelsky I, Orlita M, Gegenwart P, Chen H, Kézsmárki I, and S. Bordács 2025 *arXiv*:2504.10274

[48] Schwertfeger G F, Chang P H, Nikolic P, and Mazin I I 2025 *Phys. Rev. B* **112** 214411

[49] Li J, Yu Q, Wang Y, Song B, Zhang J, Yang S, Chen Y, Chen Y, Ma Z, Zheng S, Li Y, Liu M, Wang X, Wang S, Zhang Y, Song Y, and Yuan H 2025 *Phys. Rev. B* **112** 224426

[50] Zhou L Q, Yang F Z, Zhang S, and Zhang T T 2024 *Adv. Mater.* **36** 2309803

[51] Tan H X, Jiang Y Y, McCandless G T, Chan J Y, and Yan B H 2024 *Phys. Rev. Res.* **6** 043132

[52] Russina M, Guenther G, Grzimek V, Gainov R, Schlegel M C, Drescher L, Kaulich T, Graf W, Urban B, Daske A, Grotjahn K, Hellhammer R, Buchert G, Kutz H, Rossa L, Sauer O P, Fromme M, Wallacher D, Kiefer K, Klemke B, Grimm N, Gerischer S, Tsapatsaris N, and Rolfs K 2018 *Physica B* **551** 506

[53] Günther G, Mezei F, Füzi J, Gainov R, Krist Th, Sánta Zs, and Russina M 2019 *J. Phys. Conf. Ser.* **1316** 012008

[54] Gainov R, Mezei F, Füzi J, and Russina M 2019 *Nucl. Instrum. Methods Phys. Res. A* **930** 42

[55] Günther G and Russina M 2016 *Nucl. Instrum. Methods Phys. Res. A* **828** 250

[56] Hutanu V 2015 *J. Large-Scale Res, Facil.* **1** A16

[57] Thoma H, Luberstetter W, Peters J, and Hutanu V 2018 *J. Appl. Cryst.* **51** 17

[58] Yixi Su 2015 *J. Large-Scale Res. Facil.* **1** A27

[59] Keen D A, Gutmann M J, and Wilson C C 2006 *J. Appl. Crystallogr.* **39** 714

[60] Brooks-Bartlett M E, Banks S T, Jaubert L D C, Harman Clarke A, and Holdsworth P C W, 2014 *Phys. Rev. X* **4** 011007

[61] Gottlob A P and Hasenbusch M 1993 *Physica (Amsterdam)* **201A** 593

[62] Miyashita S 1997 *J. Phys. Soc. Jpn.* **66** 3411

[63] Lou J, Sandvik A W, and Balents L 2007 *Phys. Rev. Lett.* **99** 207203

[64] Allen J F and Misener A D 1938 *Nature (London)* **141** 75

[65] Kapitza P 1938 *Nature (London)* **141** 74

[66] Lipa J A, Swanson D R, Nissen J A, Chui T C P, and Israelsson U E 1996 *Phys. Rev. Lett.* **76** 944

[67] J. A. Lipa, J. A. Nissen, D. A. Stricker, D. R. Swanson, and T. C. P. Chui, Phys. Rev. B 68, 174518 (2003).

[68] Campostrini M, Hasenbusch M, Pelissetto A, and Vicari E 2006 *Phys. Rev. B* **74** 144506

[69] Lan T Y, Hsieh Y D, and Kao Y J 2012 *arXiv*:1211.0780

[70] Gallego S V, Etxebarria J, Elcoro L, Tasci E S, and Perez-Mato J M 2019 *Acta Crystallogr. Sect. A* **75** 438

[71] Aroyo M I, Perez-Mato J M, Capillas C, Kroumova E, Ivantchev S, Madariaga G, Kirov A, and Wondratschek H 2006 *Z. Kristallogr.-Cryst. Mater.* **221** 15

[72] Aroyo M I, Kirov A, Capillas C, PerezMato J M, and Wondratschek H, 2006 *Acta Crystallogr. Sect. A* **62** 115

[73] Birss R R and Anderson J C 1963 *Proc. Phys. Soc. London* **81** 1139

[74] Gorodetsky G, Sharon B, and Shtrikman S 1967 *Solid State Commun.* **5** 739

[75] Blume M, Corliss L M, Hastings J M, and Schiller E 1974 *Phys. Rev. Lett.* **32** 544

[76] Dillon J F, Chen E Y, Giordano N, and Wolf W P 1974 *Phys. Rev. Lett.* **33** 98

[77] Alben R, Blume M, Corliss L M, and Hastings J M 1975 *Phys. Rev. B* **11** 295

[78] Giordano N and Wolf W P 1980 *Phys. Rev. B* **21** 2008

[79] Wolf W 1990 *J. Magn. Magn. Mater.* **90** 197

[80] Fujita T C, Kozuka Y, Uchida M, Tsukazaki A, Arima T, and Kawasaki M 2015 *Sci. Rep.* **5** 9711

[81] Liang T, Hsieh T H, Ishikawa J J, Nakatsuji S, Fu L, and Ong N P 2017 *Nat. Phys.* **13** 599

[82] Wang Y, Weng H, Fu L, and Dai X 2017 *Phys. Rev. Lett.* **119** 187203

[83] Lhotel E, Petit S, Ciomaga Hatnean M, Ollivier J, Mutka H, Ressouche E, Lees M R, and Balakrishnan G 2018 *Nat. Commun.* **9** 3786

[84] Xu J, Benton O, Anand V K, Islam A T M N, Guidi T, Ehlers G, Feng E, Su Y, Sakai A, Gegenwart P, and Lake B 2019 *Phys. Rev. B* **99** 144420

[85] Kuchler R, Bauer T, Brando M, and Steglich F 2012 *Rev. Sci. Instrum.* **83** 095102

[86] Kuchler R, Worl A, Gegenwart P, Berben M, Bryant B, and Wiedmann S 2017 *Rev. Sci. Instrum.* **88** 083903

[87] Dubovik V M and Tugushev V V 1990 *Phys. Rep.* **187** 145

[88] Shindou R and Nagaosa N 2001 *Phys. Rev. Lett.* **87** 116801

[89] Taguchi Y, Oohara Y, Yoshizawa H, Nagaosa N, and Tokura Y 2001 *Science* **291** 2573

[90] Machida Y, Nakatsuji S, Onoda S, Tayama T, and Sakakibara T 2010 *Nature* **463** 210

[91] Chen H, Niu Q, and MacDonald A H 2014 *Phys. Rev. Lett.* **112** 017205

[92] Nakatsuji S, Kiyohara N, and Higo T 2015 *Nature* **527** 212

[93] Liu Z Q, Chen H, Wang J M, Liu J H, Wang K, Feng Z X, Yan H, Wang X R, Jiang C B, Coey J M D, and MacDonald A H 2018 *Nat. Electron* **1** 172

[94] Zhao K, Hajiri T, Chen H, Miki R, Asano H, and Gegenwart P 2019 *Phys. Rev. B* **100** 045109

[95] Chen H 2022 *Phys. Rev. B* **106** 024421

[96] Kübler J and Felser C 2014 *Europhys. Lett.* **108** 67001

[97] Nayak A K, Fischer J E, Sun Y, Yan B, Karel J, Komarek A C, Shekhar C, Kumar N, Schnelle W, Kübler J, Felser C, Parkin S S P 2016 *Sci. Adv.* **2** e1501870

[98] Šmejkal L, González-Hernández R, Jungwirth T, and Sinova J 2020 *Sci. Adv.* **6** eaaz8809

[99] Gornicka K, Ortiz B R, Cook M S, Zhang H, Christianson A D, and May A F 2026 *Phys. Rev. Mater.* **10** 054413

[100] Wang Y Y, Su P, Hu K Y, Li Y R, Li N, Liang H, Zhou Y, Wu D D, Sun Y, Li Q J, Zhao X, Guo P J, and Sun X F 2026 *Phys. Rev. Res.* **8** 033195

[101] Han X, Hao Y Q, Zhang J F, Xu Z C, Yao J Y, Ma Y, Yan D Y, Li G, Wang Z J, Cao H B, Shi Y G, and Xiang T 2026 *Phys. Rev. B* **113** 144105

[102] Mirebeau I, Apetrei A, Rodríguez-Carvajal J, Bonville P, Forget A, Colson D, Glazkov V, Sanchez J P, Isnard O, and Suard E 2005 *Phys. Rev. Lett.* 94 246402

[103] Gingras M J P, den Hertog B C, Faucher M, Gardner J S, Dunsiger S R, Chang L J, Gaulin B D, Raju N P, and J. E. Greedan 2000 *Phys. Rev. B* **62** 6496

# Figures and Captions

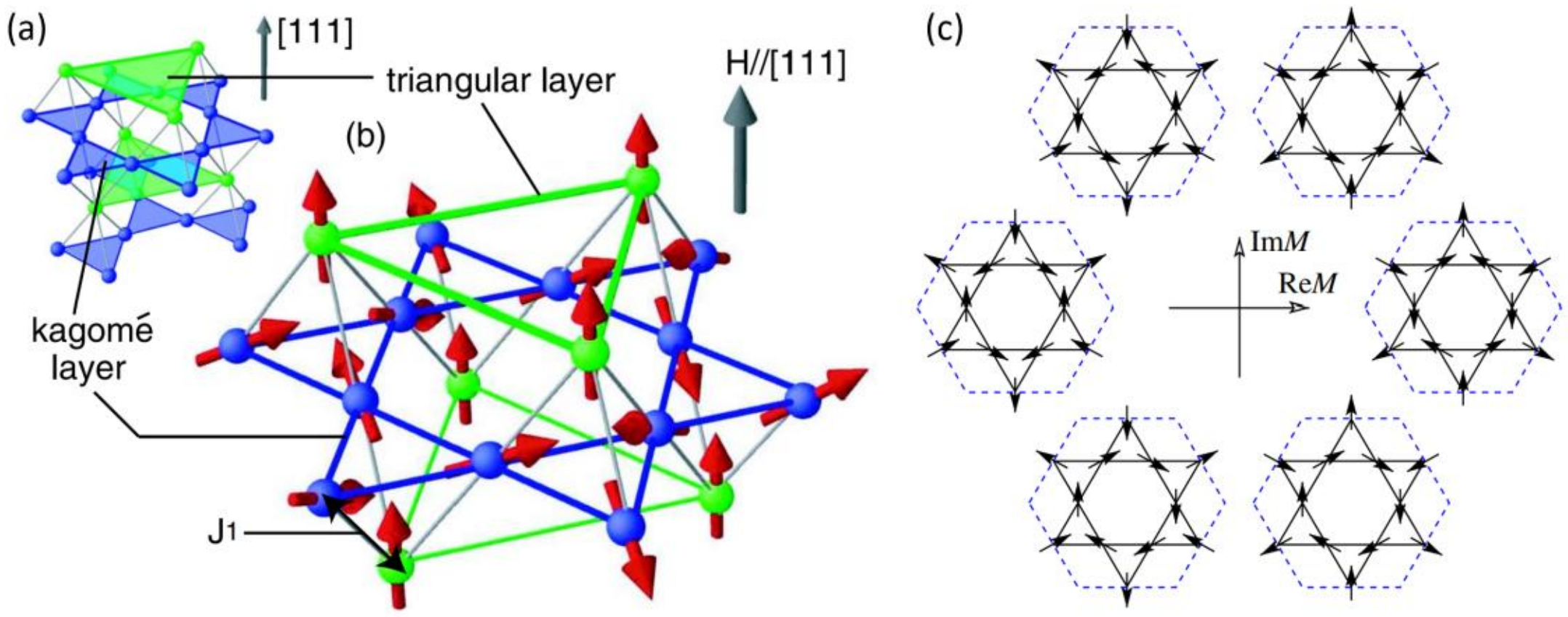

Fig. 1. (a) The pyrochlore lattice is alternating stacking of kagome and triangular layers along [111] direction. (b) A spin configuration of the kagome ice state is shown. Reproduced with permission from Ref. [17]. (c) The ground states of the dipolar spin ice on kagome have a complex-order parameter $M = |M|e^{i\phi}$ with $\phi = n\pi/3$. Reproduced with permission from Ref. [23].

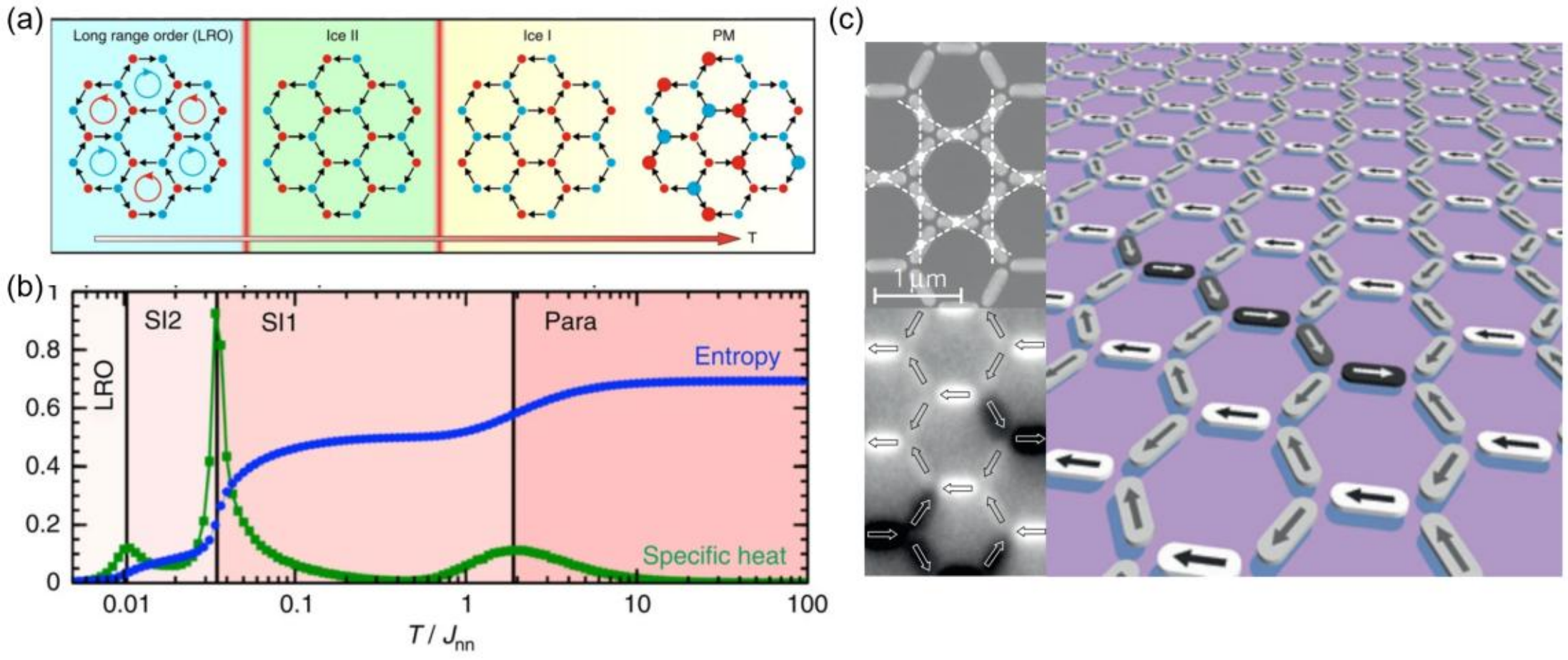

Fig. 2. (a) The magnetic phase transition of the $J_1$-$J_{DD}$ model. As the temperature decreases, there is a crossover to a disordered spin ice regime (Ice I) where the ice rule is strictly obeyed. A first second-order phase transition brings the system into a charge-ordered regime (Ice II). On reducing the temperature further, the system undergoes a second phase transition and enters an LRO phase with both spin and charge order. Each vertex represents a triangle, and the red and blue colors indicate opposite-signed magnetic charges. Reproduced with permission from Ref. [24]. (b) The simulated temperature dependences of the entropy and the specific heat of the $J_1$-$J_{DD}$ model. Reproduced with permission from Ref. [25]. (c) Schematic view of the nanolithographic array of permalloy islands with anisotropy axes along honeycomb links and the orientation of the magnetization indicated by arrows. Inset: Scanning electron microscope image of part of the sample, with the kagome lattice overlaid, together with an example of a corresponding X-ray magnetic circular dichroism image. Reproduced with permission from Ref. [30].

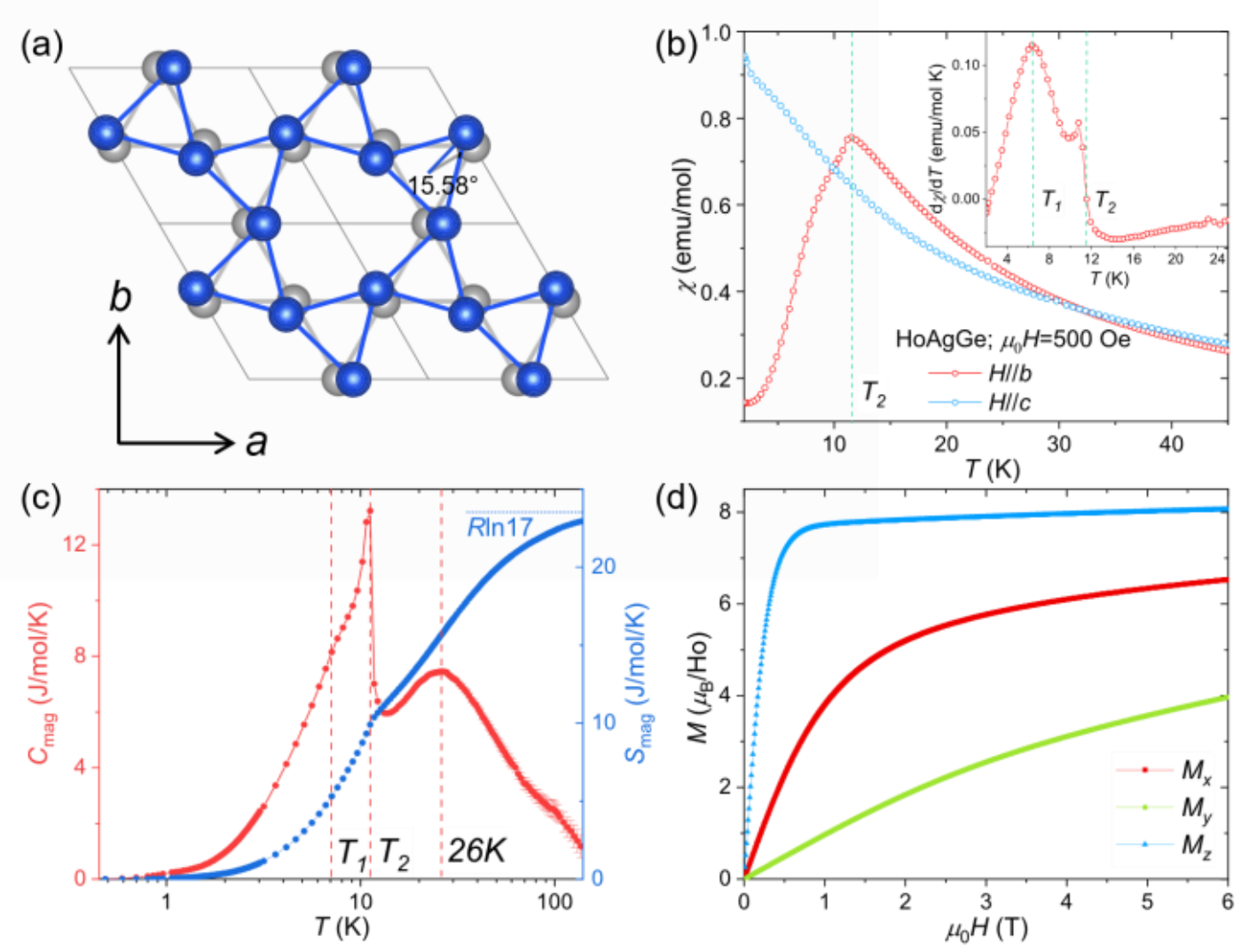

Fig. 3. (a) Blue atoms denote Ho sites in HoAgGe, which form a distorted kagome lattice in the *ab* plane; gray atoms serve as a reference for an ideal kagome lattice. The angle between the blue and gray bonds is 15.58°. (b) Low-temperature susceptibility $\chi(T)$ of HoAgGe for both H//*b* and H//*c* under 500 Oe, with $\mathrm{d}\chi(T)/\mathrm{d}T$ in the inset. (c) Magnetic contribution to the specific heat $C_{\mathrm{mag}}$ of HoAgGe with the dotted lines indicating $T_1$, $T_2$, and a broad peak at 26 K. Note that the error bars below 30 K are smaller than the symbol sizes. Magnetic entropy $S_{\mathrm{mag}}$ approaches the theoretical value of $R\ln17$ above 100 K. (d) Isothermal magnetization calculated for CEF-fitting parameters at 1.5 K for three quantization axes. Reproduced with permission from Ref. [37] (b-d).

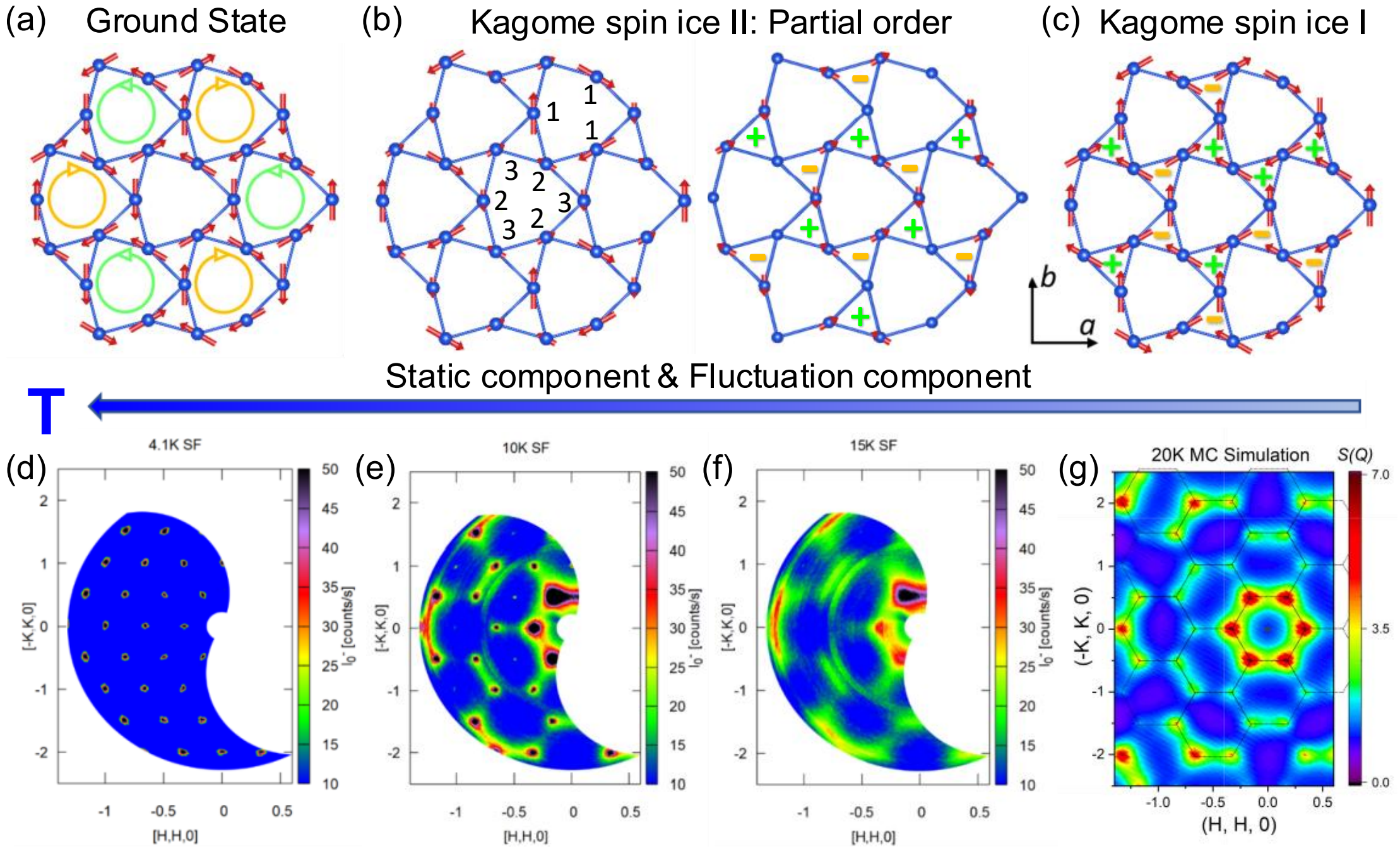

Fig. 4. (a) Illustration of magnetic structure of the fully ordered ground state. (b) Kagome ice II: partial order, including static component order and related fluctuation component. (c) Kagome ice I: short-range correlation state, with the definition of the a and b directions in panels (a)-(c) and the three inequivalent Ho sites Ho1, Ho2, and Ho3 labeled by 1, 2, and 3, respectively, for simplicity. The SF channel of polarized neutron diffuse scattering reveals magnetic correlations of HoAgGe in the ab plane at 4 K (d), 10 K (e), and 15 K (f), together with the structure factor $S(Q)$ for the kagome ice I state at $T = 20$ K (g) from MC simulations based on the quasi-2D spin model. The schematics of the Brillouin zones contain the vertices of a hexagon, shown as K points. Reproduced with permission from Ref. [39].

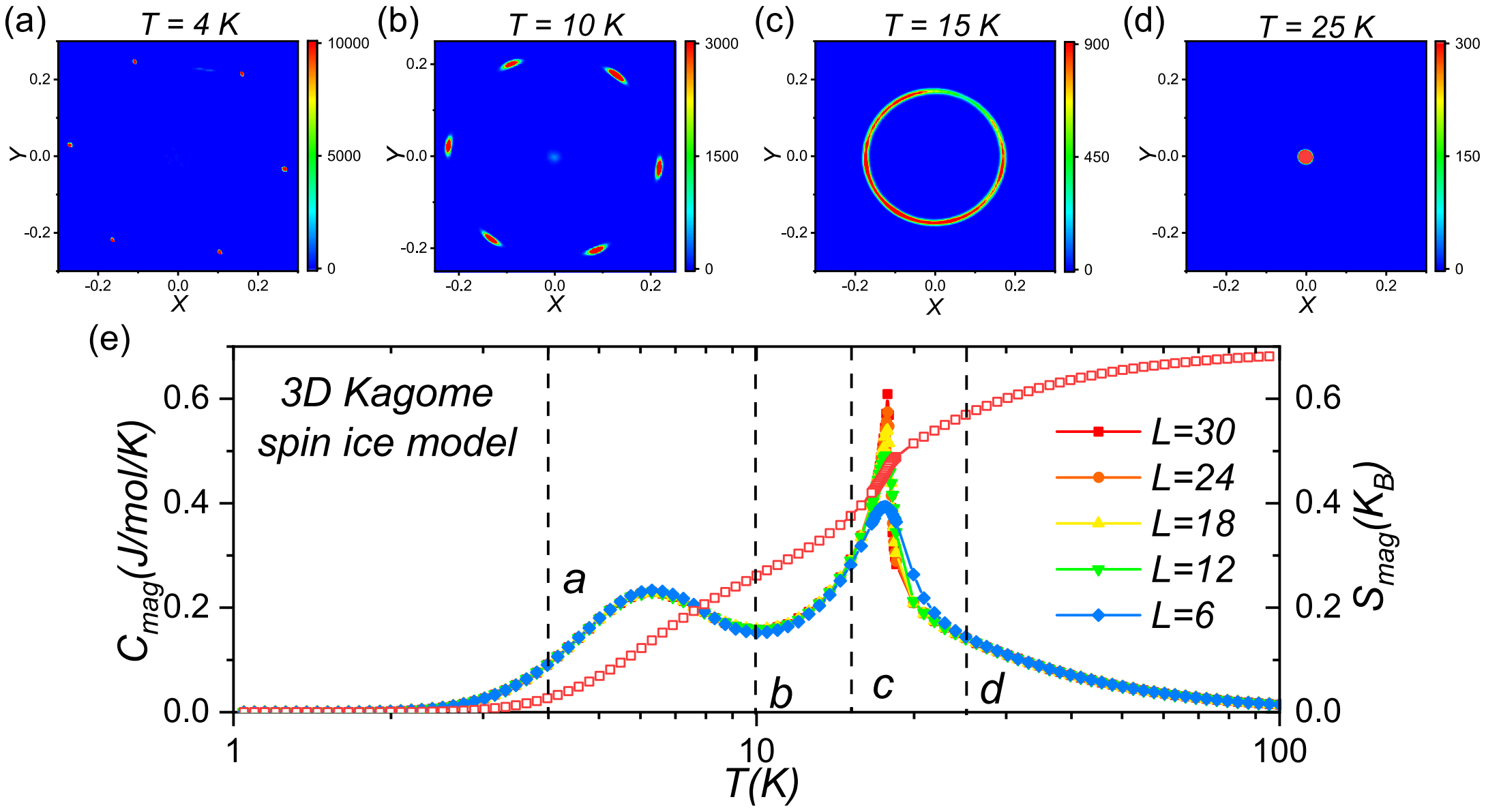

Fig. 5. The distribution of the complex-order parameter $M$ is shown at various temperatures, (a) $T = 4$ K, (b) $T = 10$ K, (c) $T = 15$ K, and (d) $T = 25$ K. (e) Simulated low-temperature magnetic specific heat $C_{\mathrm{mag}}$ and entropy $S_{\mathrm{mag}}$ curve with lattice size $L$ = 6, 12, 18, 24, and 30. Reproduced with permission from Ref. [39].

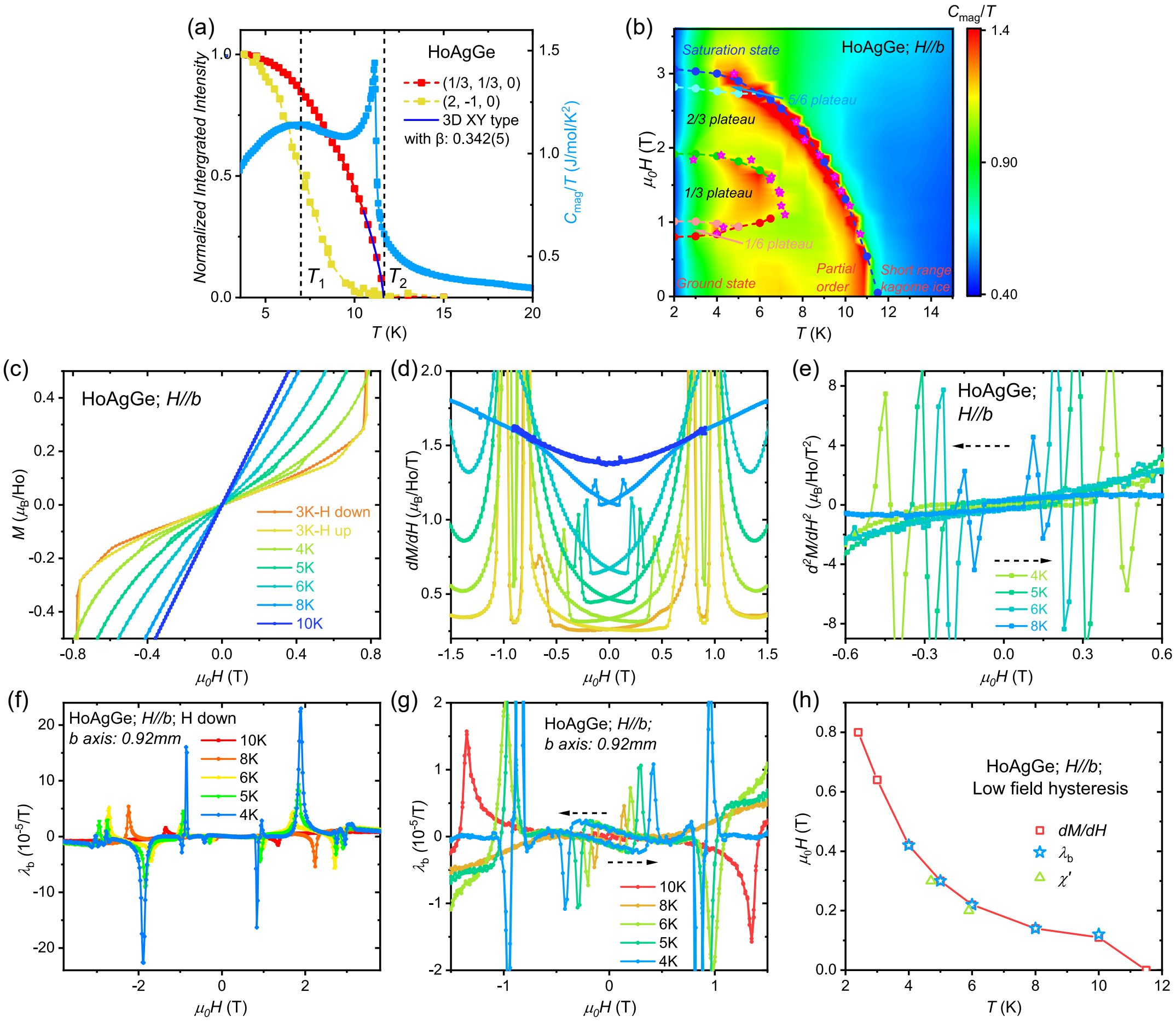

Fig. 6. (a) Integrated intensity of the magnetic peak (1/3, 1/3, 0) and nuclear site (2, −1, 0) from 15 K down to 3.8 K according to the neutron diffraction, and the magnetic specific heat $C_{\text{mag}}/T$ of HoAgGe from 20 K down to 2 K, with the dotted lines indicating the onset of $T_1$ and $T_2$. (b) H-T phase diagram of HoAgGe under $H//b$ as derived from $M(H)$ (filled circles) and $C_{\text{mag}}$ and $\Gamma_{\text{H}}$ (empty stars) measurements, with the color coding represents the magnetic specific heat $C_{\text{mag}}/T$. (c) Magnetization $M$, (d) its derivative $\text{d}M/\text{d}H$, and (e) its second derivative $\text{d}^2M/\text{d}H^2$ curves of HoAgGe under $\text{H}//b$ with both H increasing and decreasing conditions at various temperatures. (f) Field-dependent magnetostriction $\lambda_{\text{b}}$ for HoAgGe along the $b$-axis under $\text{H}//b$ obtained upon the H decreasing condition at various temperatures. (g) Enlargement of the low field region of magnetostriction $\lambda_{\text{b}}$ data with both the H increasing and decreasing conditions, with the increasing dataset obtained through antisymmetric operation of the H decreasing dataset in panel (g) on magnetic fields. (h) Field and temperature dependence of low field hysteresis for HoAgGe under $\text{H}//b$. Reproduced with permission from Ref. [39].

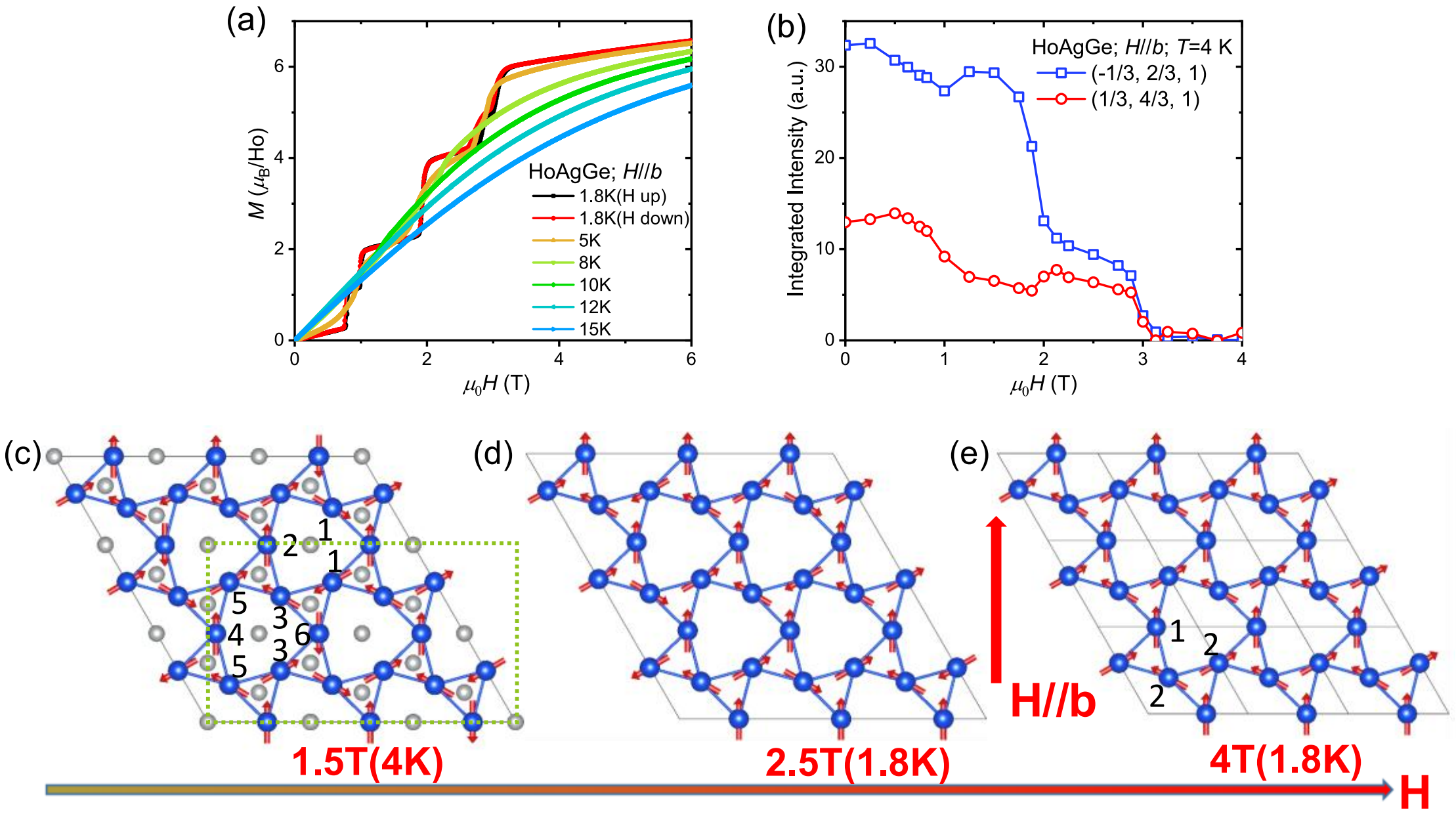

Fig. 7. (a) Isothermal in-plane (H//*b*) magnetization for HoAgGe at various temperatures. (b)Integrated intensity of magnetic peak (–1/3, 2/3, 1) and (1/3, 4/3, 1) versus field at 4 K. (c) Refined magnetic structure of HoAgGe at H = 1.5 T and T = 4 K. The refinement was done in the $\sqrt{3}\times\sqrt{3}$ light-green rectangle. The six inequivalent Ho sites are labeled by numbers 1 to 6 for simplicity. (d) Refined magnetic structure of HoAgGe at H = 2.5 T and T = 1.8 K. (e) Refined magnetic structure of HoAgGe at H = 4 T and T = 1.8 K, with the two inequivalent Ho sites labeled by 1 and 2. Reproduced with permission from Ref. [37].

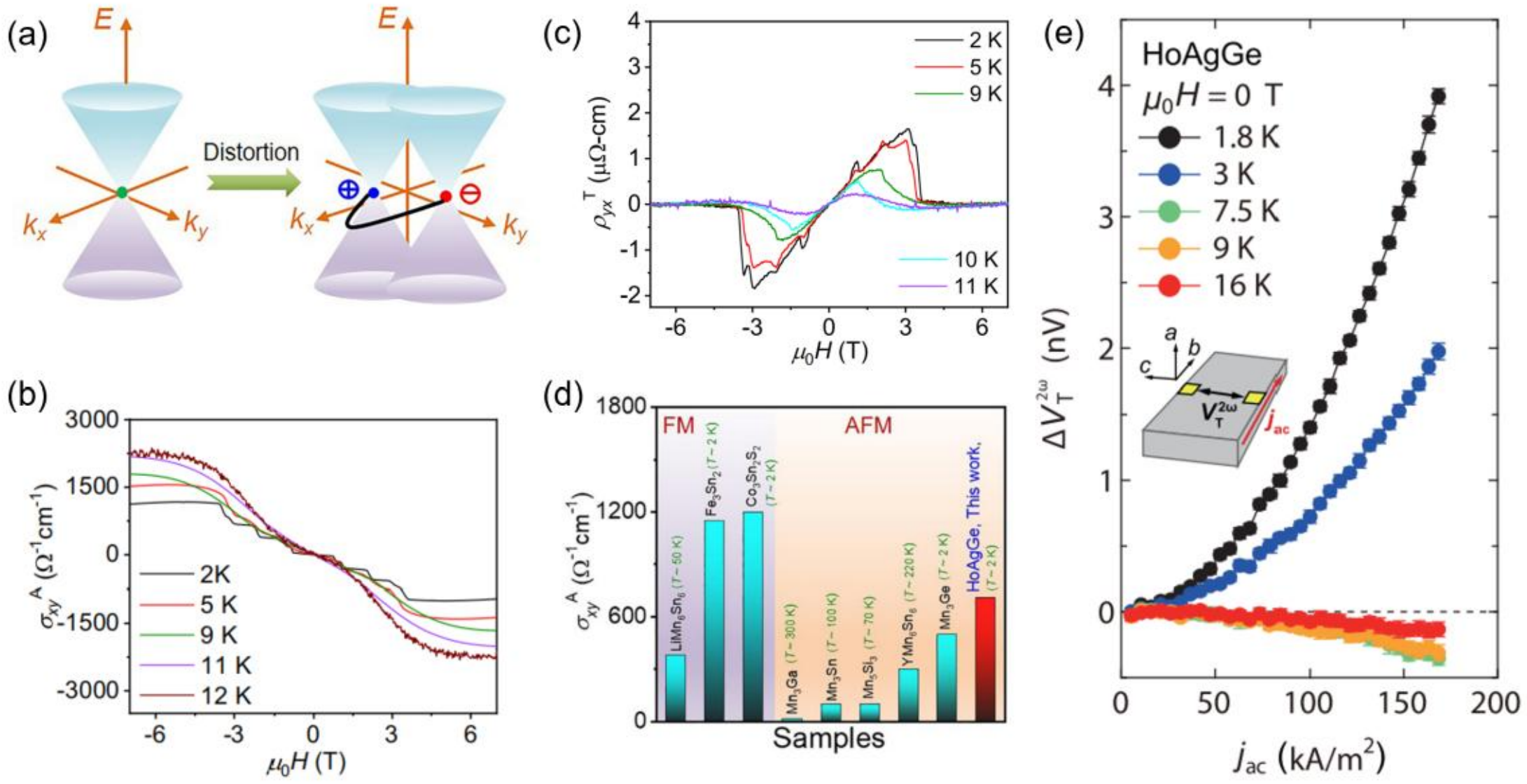

Fig. 8. (a) Schematic representation of Left panel: Dirac cone in momentum space due to the kagome lattice in real space. Right panel: Splitting of Dirac cone into Weyl cones due to distortion of the kagome lattice. (b) Anomalous Hall resistivity and (c) topological Hall resistivity at different temperatures. Measurement configuration: H//*a* and I//*c* of HoAgGe crystal. (d) Comparison of intrinsic AHC value of present system with previously reported FM and AFM ordered compounds. Reproduced with permission from Ref. [43] (a-d). (e) Temperature dependence of the $2\omega$ component of the NLTC measurements. A schematic experimental setup of the NLTC measurements is shown in the inset of (e). Reproduced with permission from Ref. [41].

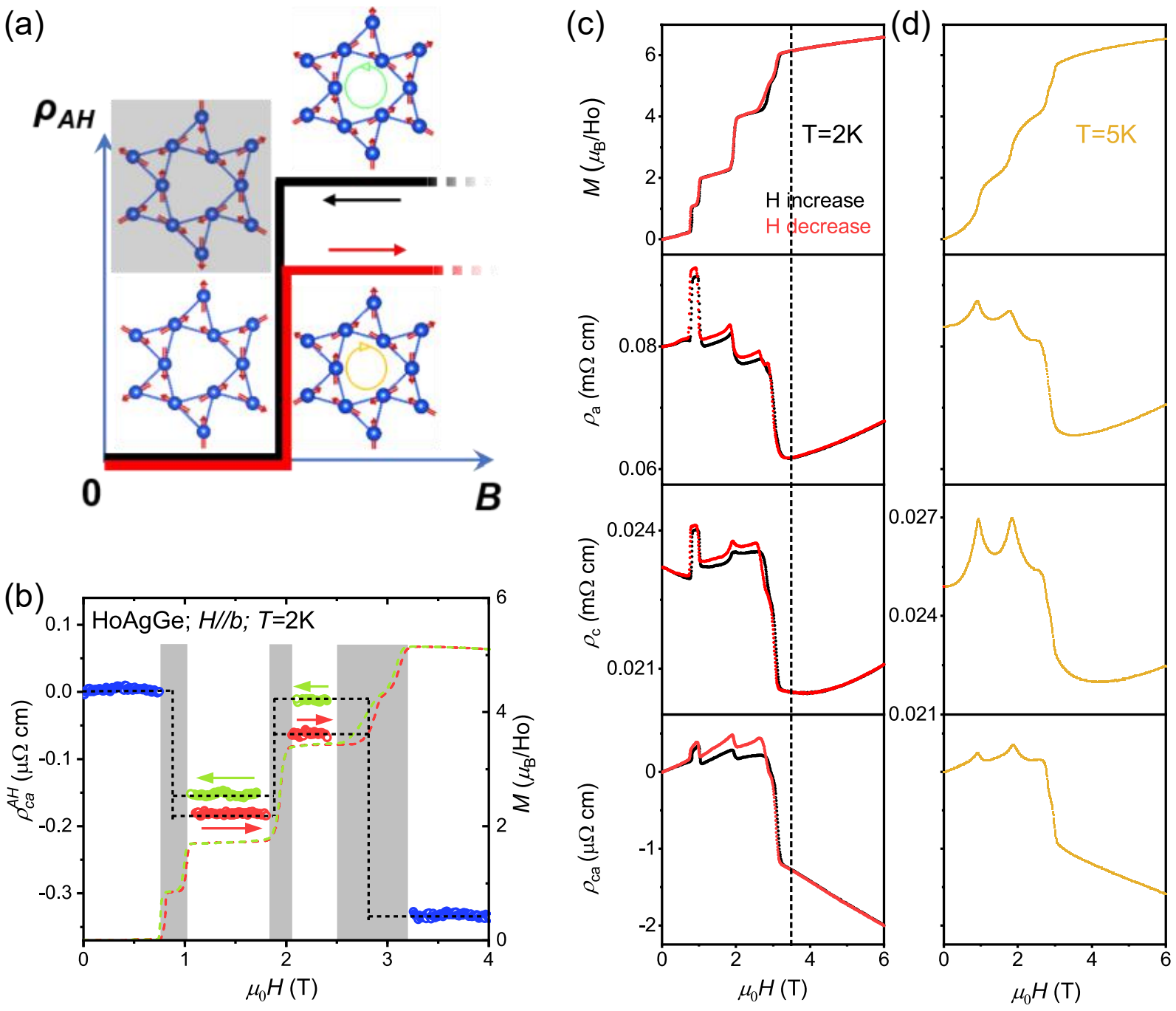

Fig. 9. (a) Illustration of the finite-field hysteresis of the anomalous Hall resistivity size due to emergent time-reversal-like degenerate states. The two states on the finite-field plateau are $S_{1/3}$ (top right) and $S'_{1/3}$ (bottom right). Depicted at the left are the two degenerate time-reversal partners of the kagome ice ground state (one greyed out for better contrast) which have zero AHE. (b) Open circles display the anomalous part $\rho_{ca}^{AH}$ (constantin-field) of the Hall resistivity ρca of HoAgGe under H//*b* at 2 K, through subtracting the ordinary field-linear Hall part, with dashed lines linking the $\rho_{ca}^{AH}$ plateau values and red and green arrows indicating increasing and decreasing field. Dashed coloured lines display the corrected magnetization M after subtracting an H linear term, with the grey regions indicating the transitions between different magnetic plateaus. For H//*b*, the magnetization *M*, the *a*-axis MR $\rho_a$, the *c*-axis MR $\rho_c$, the Hall resistivity ρca are displayed at 2 K (c), 5 K (d). Reproduced with permission from Ref. [38].

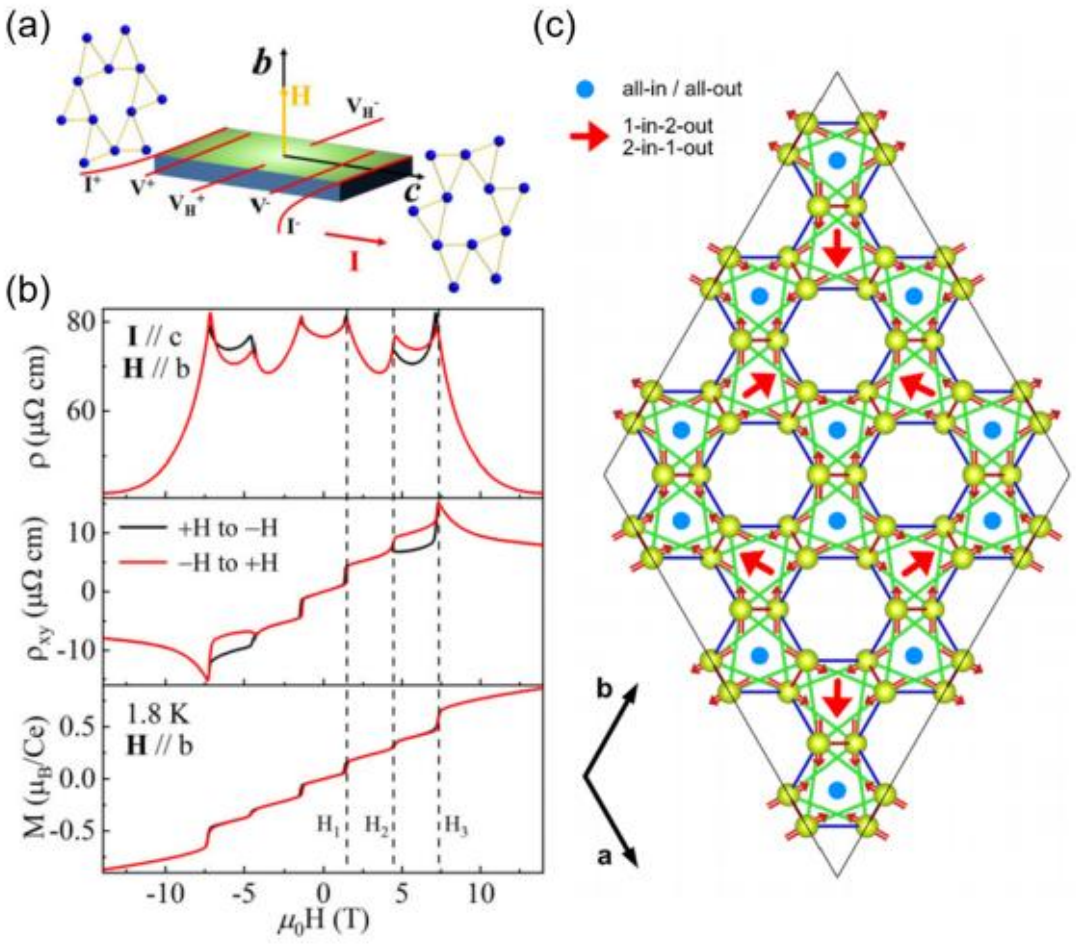

Fig. 10. (a) Schematic diagrams of the electronic transport measurement configuration used. (b) Magnetic-field-dependent resistivity (upper panel), Hall resistivity (middle panel), and magnetization (lower panel) corresponding to the measurement configuration. The black lines and the red lines represent the measurement results of the magnetic field sweeping from +14 to −14 T and from −14 to +14 T, respectively. Reproduced with permission from Ref. [100]. (c) Magnetic ground state of $Ce_3MgBi_5$ shown in the 3 × 3 magnetic unit cell. The magnetic unit cell consists of 36 Ce triangles, of which 24 consist of all-in–all-out spins and 12 consist of two-in-one-out or one-in-two-out spins. The broad red arrows show the net moments of 1-in-2-out/2-in-1-out spins. Reproduced with permission from Ref. [101].

Table 1. Comparison of kagome spin ice, spin ice, artificial kagome spin ice, and frustrated magnets in terms of structure, zero-field magnetic structure, magnetization, and electronic transport properties.

| Material | | Structure/ space group | Magnetic structure | Magnetization | Electronic transport | References |
| --- | --- | --- | --- | --- | --- | --- |
| Kagome spin ice | HoAgGe | Hexagonal/ P-62m | Kagome ice rule; two-in-one-out or one-in-two-out | Fractional plateaus 1/3, 2/3 for H//*b* below $T_1$~7 K | Metal; AHE and MR hysteresis at 1/3 and 2/3 plateaus | [37-39] |
| Spin ice | $Dy_2Ti_2O_7$/ $Ho_2Ti_2O_7$ | Cubic/ Fd-3m | Spin ice; two-in-two-out | Kagome ice plateau for H//[111] below ~1 K | Insulator | [8-14] |
| Artificial kagome spin ice | Co connected honeycomb | 2D lithographic honeycomb | Vertex two-in-one-out or one-in-two-out; edge chiral loops | Hysteretic; no fractional plateau | THE below ~50 K from edge chiral loops | [33] |
| Kagome antiferromagnet | $Ce_3MgBi_5$ | Hexagonal/ P63/mcm | Mixed all-in-all-out and two-in-one-out or one-in-two-out | 1/3 and 1/2 plateaus for H//*b* below ~4.5 K | Metal; AHE and MR hysteretic at 1/2 plateau | [99-101] |
| Tripod kagome magnet | $Dy_3Mg_2Sb_3O_{14}$ | Rhombohedral/ R-3m | Magnetic-charge ordering below ~0.3 K | No fractional plateau | Insulator | [34,35] |

**Notes:** The magnetic structures refer to the low-temperature ordered states for HoAgGe and $Ce_3MgBi_5$, spin ice $Dy_2Ti_2O_7$/$Ho_2Ti_2O_7$ and tripod kagome magnet $Dy_3Mg_2Sb_3O_{14}$ with no long-range order, and artificial kagome spin ice at room temperature. Magnetization and transport data are shown at the temperatures indicated.